\documentclass[aps,prl,twocolumn]{revtex4-2}
\usepackage{amsmath}
\usepackage{latexsym}
\usepackage{amssymb}
\usepackage{graphics,epstopdf}
\usepackage{amsmath,amssymb,amsthm}
\theoremstyle{plain}

\usepackage{graphicx}
\usepackage{enumerate}
\usepackage[colorlinks=true, citecolor=blue, urlcolor=blue ]{hyperref}
\usepackage{mathtools}

\begin{document}
\title{ Optomechanical reconstruction of phase-space commutation algebras}
\author{Soham Bose}
\email{sohambose139@gmail.com}
\affiliation{Department of Physics, Brahmananda Keshab Chandra College, Kolkata, India-700108}
\author{Pinaki Patra}
\thanks{Corresponding author}
\email{monk.ju@gmail.com}
\affiliation{Department of Physics, Brahmananda Keshab Chandra College, Kolkata, India-700108}

\date{\today}

\begin{abstract}
We develop an ancilla-assisted optomechanical framework for the complete reconstruction of a general central commutation algebra of mechanical phase-space observables. Controlled sequences of pulsed optomechanical interactions encode projected mechanical commutators into nonlinear Kerr-like optical phases that are independent of the initial mechanical state in the ideal impulsive regime. We establish a identifiability criterion and demonstrate that conventional position-dependent interactions remain insufficient for complete reconstruction, even when unequal-time commutators are accessible. To overcome this limitation, we construct a momentum-sensitive effective optomechanical Hamiltonian motivated by the moving-boundary formulation of multimode radiation pressure. Simultaneous excitation of two optical supermodes enables the realization of four linearly independent phase-space interaction directions. The reconstruction is independent of the particular optical detection mechanism, with mode-resolved Stokes-like measurements presented as an experimental realization. Explicit analytical expressions are obtained for all six independent components of the commutation matrix of a four dimensional phase-space. Subject to the realization and independent calibration of the effective interaction Hamiltonian, the proposed framework provides an operational route towards investigating departures from canonical phase-space commutation relations.
\end{abstract}
 
 \maketitle
% \begin{quotation}
% \end{quotation}
%\linespread{1.5}
\section{Introduction}
 In the standard von Neumann measurement framework, quantum measurements involve controlled interactions between a system and a measurement apparatus, through which information about physical observables is transferred to experimentally accessible quantities \cite{Qmeasure1}. While conventional projective measurements provide information about individual observables, the non-commuting observables can only be simultaneously measured with limited precision \cite{gissin1}.  A projective measurement does not directly access the non-self-adjoint products of noncommuting self-adjoint observables \cite{quantum0,quantum1,quantum2,quantum3}.
Thus, although the algebra (commutation relations) of phase-space observables are well-established, its direct experimental probe is not immediate \cite{weak0,weak1,weak2,weak3}. Generalized measurements, weak-measurement protocols, and ancilla-assisted sequential interactions provide alternative strategies for investigating the algebraic structure of quantum observables \cite{weak0,weak1,weak2,weak3,weak4,weak5,weak6,weak7}. However,  measurement protocols for accessing noncommuting observables with the help of  weak interactions, generalized quantum measurements, or controlled sequential interactions with auxiliary systems, enable the extraction of information about operator products and commutators that are not directly accessible through conventional projective measurements. Ancilla-assisted measurement protocols based on cavity optomechanics provide a promising platform for investigating the quantum properties of mechanical phase-space observables \cite{cavityopto1,pivoski,cavityopto2,cavityopto3}. In such systems, controlled interactions between optical and mechanical degrees of freedom enable information about mechanical observables to be transferred to an optical field and subsequently extracted through interferometric measurements \cite{cavityopto1,pivoski,cavityopto2,cavityopto3}. Most of the convensional optomechanical scheme relies on the interaction of the input optical beam with the an oscillator inside an optical cavity, in which two mirror arms of the cavity act as the oscillator \cite{radiationpressure}. \\ 
In this paper, we show that the convensional optomechanical scheme with position-dependent optomechanical interactions directly access only a subspace of mechanical phase-space, thus unable to construct full phase-space algebra faithfully. However, if we incorporate momentum shift of the mechanical oscillator in cavity through the input optical beam, then the momentum-position coupling enables us to estimate full phase-space algebra. Photon-number dependent momentum shift in the optomechanical Hamiltonian is achievable by experimental means if we consider multimode input photon-beams \cite{photondepend1,photondepend2,momentumshift}. After the optomechanical intercation, the photon beam aquires a nonlinear Kerr-like phase, which encodes the information of phase-space commutation algebra \cite{pivoski,cavityopto2,cavityopto3,photondepend1,photondepend2,momentumshift}. Aim is to extract the commutation relations from the Kerr-like phase. Operationally, this can be done by suitably estimating the photocurrents corresponding to Stokes-like measurements, in which the optical modes under study are made to interact with phase-shifted reference beams. The measured current through photodetectors are proportionl to the number operators corresponding to the resulting optical modes \cite{stokes1,stokes2,stokes3,stokes4}. Thus, the combined protocol of cavity optomechanics and Stokes-measurement enables us to estimate phase-space commutation relation by experimental means. \\
The article is organized as follows. At first, we formulate the mechanical dynamics associated with an unknown central phase-space commutation algebra and establish the optomechanical encoding of projected commutators into nonlinear optical phases. Then we investigate the identifiability of the commutation matrix and demonstrate the limitations of conventional position-dependent interactions, even when unequal-time commutators are accessible. To make the paper self-contained, we revisit the formalism of \cite{radiationpressure} to  introduces a momentum-sensitive effective optomechanical Hamiltonian based on the moving-boundary formulation of multimode radiation pressure. Then we develop the complete reconstruction protocol by simultaneously populating two optical supermodes and comparing oppositely oriented interaction loops at two independently calibrated optical populations. Finally, we present  mode-resolved Stokes-like measurements as an experimental realization of the proposed  reconstruction protocol.
\section{Unknown phase-space commutation algebra}
Consider a $2d$-dimensional phase-space operator vector
\begin{equation}
	\hat{R} = (\hat{X}_{1}, ...., \hat{X}_{2d})^T = (\hat{x}_{1}, ...,\hat{x}_{d}, \hat{p}_{1}, ..., \hat{p}_{d})^T,
\end{equation}
satisfy a central commutation algebra
\begin{equation}
	[\hat{X}_{\alpha},\hat{X}_{\beta}]=i\Omega_{\alpha\beta}\mathbb{I},\;\text{where}\; \Omega^T=-\Omega \in \mathbb{R}^{2d\times 2d}.
\end{equation}
Throughout the manuscript, we write $\mathbb{I}$ as the identity operator without specifying its order, unless otherwise specified. The elements $\Omega_{\alpha\beta}$ of $\Omega$ are unknown constants, which we  wish to determine experimentally. For instance, if background phase-space satisfy the canonical algebra, then the experiment should reveals the commutator matrix $\Omega$ as
\begin{equation}\label{Omegacan}
\Omega_{\text{can}}=\hbar J_{2d},\; \text{with}\; J_{2d}=\left(\begin{array}{cc}
0 & \mathbb{I}_d \\
-\mathbb{I}_d & 0
\end{array}\right)  \in Sp(2d,\mathbb{R}).
\end{equation}
We do not impose any particular structure on the constant commutation matrix $\Omega$ beyond its reality and antisymmetry. In particular, neither the canonical form nor the nondegeneracy of $\Omega$ is assumed a priori. Nonetheless, we can assume following postulates.
\begin{itemize}
	\item Physical observables are represented by self-adjoint operators on a Hilbert space. 
	\item Time evolution of an isolated system is unitary.
	\item Mechanical phase-space operators satisfy a central commutation algebra.
\end{itemize}
For mathematical consistency of the exponentiated interaction operators to be appeared in our computations,  we assume a regular representation of the Weyl algebra associated with the central commutation matrix $\Omega$ \cite{weyl1,weyl2}. In particular, the unitary operators $W(u) = e^{iu^T\hat{R}}$ satisfy the Weyl group-commutator relation
\begin{equation}
	W(u)W(v)W(-u)W(-v)= e^{-iu^T\Omega v}\mathbb{I}.
\end{equation}
For a strongly continuous one-parameter ($t$) unitary group, satisfying $U(t_{1}+t_{2})=U(t_{1})U(t_{2})$, $U^\dagger(t)U(t)=\mathbb{I}=U(0)$, Stone's theorem confirms the existence of a self-adjoint operator $\hat{H}$ such that \cite{stones1,stones2}
\begin{equation}\label{unitaryh}
U(t)=e^{-it\hat{H}/\hbar}.
\end{equation} 
 Here $\hat{H}/\hbar$ is the generator of time-translation and $\hbar$ is reduced Planck constant.  In the Heisenberg representation the time-evolution of phase-space observables are governed by
\begin{equation}\label{heisenbergrep}
	\hat{X}_{\alpha}(t)= U^\dagger(t)\hat{X}_{\alpha}(0)U(t).
\end{equation}
~\eqref{heisenbergrep} can equivalently be written as
\begin{equation}\label{heisenbergeq2}
	\dot{\hat{X}}_{\alpha}=i\hbar^{-1}[\hat{H},\hat{X}_{\alpha}].
\end{equation}
Dot denotes the derivative with respect to time.
Since time translations are generated by the energy operator, namely the Hamiltonian, let us consider a quadratic mechanical Hamiltonian
\begin{equation}\label{HMform}
	\hat{H}_{\text{M}}= \frac{1}{2} \hat{R}^T G \hat{R},
\end{equation}
where the real symmetric positive-definite matrix $G$ encodes the details of mechanical parameters (for instance, mass and frequency of an oscillator). Using ~\eqref{HMform} in ~\eqref{heisenbergeq2}, we write
\begin{equation}\label{dRdt}
\dot{\hat{R}}= A\hat{R},\; \text{with}\; A=\hbar^{-1}\Omega G.
\end{equation}
In this paper, we restrict the mechanical parameters to be time-independent constants. Equation ~\eqref{dRdt} can thus be solved to write the solution
\begin{equation}\label{St}
	\hat{R}(t)=S(t)\hat{R}(0),\; \text{where}\; S(t)=\exp(At).
\end{equation}
Since $G^T=G$ and $\Omega^T=-\Omega$, the dynamical matrix satisfies 
\begin{equation}
A\Omega+\Omega A^T=0 \implies S(t)\Omega S^T(t)=\Omega;\;  S(0)=\mathbb{I}.
\end{equation}
 In other words, the group property of the mechanical propagator implies 
\begin{equation}\label{st1t2}
	S(t_{1}) \Omega S^T(t_{2})= S(\tau) \Omega;\; \tau=t_{1}-t_{2}.
\end{equation}
With the help of ~\eqref{st1t2} and ~\eqref{St}, we can write the unequal time commutation relations
\begin{equation}\label{delayedcommut}
	[\hat{X}_{\alpha}(t_{1}), \hat{X}_{\beta}(t_{2})]= i [S(\tau) \Omega]_{\alpha\beta} \mathbb{I}.
\end{equation}
\section{Optomechanical encoding of mechanical observables} 
Let us consider that the optical modes $\hat{a}_{\text{L}}$ satisfy the Bosonic commutation relation 
\begin{equation}
	[\hat{a}_{\text{L}},\hat{a}_{\text{L}}^\dagger]=1,
\end{equation}
which is known. We are investigating the mechanical phase-space algebra assuming the known optical algebra. Suppose, a mechanical oscillator $\hat{H}_{\text{M}}$ is interacted with the optical  mode $\hat{a}_{\text{L}}$ inside an optical cavity \cite{pivoski}. 
The optomechanical  interaction is assumed to be 
\begin{equation}
\hat{H}_{\text{int}}(t)=- \hbar \hat{n}_{\text{L}} g^T \hat{R},\;\text{with}\; \hat{n}_{\text{L}}= \hat{a}_{\text{L}}^\dagger \hat{a}_{\text{L}}.
\end{equation}
The interaction strength  $g=(g_1,....,g_d,0,...,0)^T$ is given by the position coupling coefficients $g_j$, which are equivalent to calibrated optical angular-frequency shifts per unit mechanical displacement. We assume that $g_j$ are time-independent. We work in a rotating frame with respect to the free optical Hamiltonian and consider a lossless optomechanical interaction. Accordingly, the total Hamiltonian is given by
\begin{equation}\label{Htot}
	\hat{H}_{\text{tot}}= \hat{H}_{\text{M}}+ \hat{H}_{\text{int}},
\end{equation}
and the optical number operator $\hat{n}_{\text{L}}$ commutes
\begin{equation}
[\hat{n}_{\text{L}}, \hat{H}_{\text{tot}} ]=0.
\end{equation}
In other words, the mean photon number $n_{\text{L}}=\langle \hat{n}_{\text{L}}\rangle$ is conserved.
What follows is that the time evolution of phase-space vector reads
\begin{equation}
	\hat{R}(t)=S(t)\hat{R}(0) +\hbar\hat{n}_{\text{L}} [\mathbb{I}-S(t)] G^{-1}g,
\end{equation}
where second term represents the optomechanical backreaction.  We assume that the interaction duration is sufficiently short that both the free mechanical evolution and the associated photon-number enhanced corrections to the optical phase can be neglected over the relevant photon-number distribution.
In particular, we consider a short-pulse interaction, i.e., the optomechanical interaction interval $T_{\text{int}}$ is such that $\nu_{\text{max}} T_{\text{int}} \ll 1$, where $\nu_{\text{max}}$ is the largest normal-mode frequency of the oscillator. Then the optomechanical  evolution operator within the impulsive approximation is given by
\begin{equation}
	U_{I} \simeq e^{i\hat{n}_{\text{L}}\hat{Q}},\; \text{with}\; \hat{Q}= g^T\hat{R} T_{\text{int}}.
\end{equation}
Since optical mode  and oscillator co-ordinates commute to each other ($[\hat{Q},\hat{a}_L]=0$), $U_I$ is unitary. Moreover, the output signal after the optomechanical interaction is given by
\begin{equation}
	\hat{a}_{\text{L,out}}=\hat{U}_I^\dagger\hat{a}_{\text{L}}\hat{U}_I=\hat{a}_{\text{L}} e^{i\hat{Q}},
\end{equation}
which indicates that the optomechanical interaction is a phase interaction. Hence, an interaction between the mechanical oscillator state $\hat{\rho}_{\text{M}}$ does not change the mean photon number of the optical beam. In particular,
\begin{equation}
	\hat{n}_{\text{L,out}}=\hat{a}_{\text{L,out}}^\dagger\hat{a}_{\text{L,out}}=\hat{a}_{\text{L}}^\dagger \hat{a}_{\text{L}}=\hat{n}_{\text{L}}.
\end{equation}
Let us consider that the optical beam is prepared as a coherent state $\vert \alpha\rangle$. Accordingly, the  optomechanical state is given by
\begin{equation}
	\hat{\rho}_{\text{tot}}= \vert\alpha\rangle\langle\alpha\vert\otimes\hat{\rho}_{\text{M}}.
\end{equation}
The expectation value of the $r$-th moment of the optical moment on the state  $	\hat{\rho}_{\text{tot}}$ is then given by
\begin{equation}
	\langle \hat{a}_{\text{L,out}}^{r} \rangle =\alpha^r \chi_{Q}(r),
\end{equation}
where the characteristic function of the oscillator is
\begin{equation}\label{chiQs}
	\chi_{Q}(s)=\langle e^{is\hat{Q}}\rangle_{\hat{\rho}_{\text{M}}}.
\end{equation}
For a two dimensional mechanical anisotropic oscillator with oscillator parameter matrix 
\begin{eqnarray}\label{Gosc}
G &=& \text{diag}(K,M^{-1}),\; \text{with}\;  M=\text{diag}(m_1,m_2),\\ 
 K &=& \text{diag}(\mu_1,\mu_2),\; \mu_j=m_{j}\omega_j^2,
\end{eqnarray}
the Hamiltonian ~\eqref{HMform} is separable in its algebraic form.  However, since the underlying commutation matrix $\Omega$ is unknown, the mechanical equations of motion need not be dynamically decoupled. In particular,  the dynamical evolution equation
$\dot{\hat{R}}=A\hat{R}$, with
\begin{equation}
	A=\frac{1}{\hbar}\left(\begin{array}{cccc}
		0 & \mu_2 \Omega_{12} & \frac{\Omega_{13}}{m_1} & \frac{\Omega_{14}}{m_2} \\
		- \mu_1 \Omega_{12} & 0 & \frac{\Omega_{23}}{m_1} & \frac{\Omega_{24}}{m_2} \\
		- \mu_1 \Omega_{13} &  - \mu_2 \Omega_{23} & 0 & \frac{\Omega_{34}}{m_2} \\
		- \mu_1 \Omega_{14} &  - \mu_2 \Omega_{24}  & - \frac{\Omega_{34}}{m_1} & 0
	\end{array}\right),
\end{equation}
indicate the dynamical coupling between mechanical degrees of freedom, depending upon the elements of commutation matrix. 
If we consider time independent coupling parameter
\begin{equation}\label{coupling}
	g=(g_1,g_2,0,0)^T,
\end{equation}
then the interaction Hamiltonian reads
\begin{equation}
	\hat{H}_{\text{int}}= -\hbar\hat{n}_{\text{L}} (g_1\hat{x}_1 + g_2\hat{x}_2).
\end{equation}
The  interaction happens between $\hat{n}_{\text{L}}$  and the joint coordinate. Accordingly,
\begin{equation}
	\hat{Q}=(g_1\hat{x}_1 + g_2\hat{x}_2) T_{\text{int}}=h^T\hat{R},\; \text{with}\; h=T_{\text{int}}g.
\end{equation}
Consequently, $\hat{a}_{\text{L,out}}=\hat{a}_{\text{L}} e^{i\hat{Q}}$. Now let us consider two experimentally controlled mechanical observables 
\begin{equation}
\hat{Q}_j=h_j^T\hat{R},\;  h_j=T_{\text{int}}\mathcal{G}^{(j)},\; \mathcal{G}^{(j)}=(g_{j1},g_{j2},0,0)^T,
\end{equation}
for two sets of controllable measurements. We can write
\begin{equation}\label{QiQjcommutator}
[\hat{Q}_i,\hat{Q}_j]= iC_{ij}\mathbb{I},\; \text{with}\; C_{ij}= h_i^T\Omega h_j;\; i,j=1,2.
\end{equation}
The quantity $C_{ij}$ is precisely what we wish to determine through optical measurements. In particular, the connection between $C_{12}=-{C}_{21}$ is 
\begin{equation}\label{C12Omega12connect}
C_{12}=T_{\text{int}}^2 (g_{11}g_{22}-g_{12}g_{21})\Omega_{12}.
\end{equation}
Equation~\eqref{C12Omega12connect} can be solved uniquely for the commutation parameter, provided that the measurement-setting  $\Pi_h^{(2)}$  is nonsingular,  
\begin{equation}
\text{det}(\Pi_h^{(2)}) \neq 0,\;
\text{where}\;	\Pi_h^{(2)}=T_{\text{int}}\left(\begin{array}{cc}
g_{11} & g_{12}\\
g_{21} & g_{22}
	\end{array}\right).
\end{equation}
We consider that the same optical mode interacts with the mechanical oscillator throughout the sequence and that mechanical free evolution over the entire loop is negligible.
 Following \cite{pivoski}, for a four-pulse optomechanical interaction in phase-space, the group-commutator operation is given by
\begin{equation}\label{Uijnorm}
U_{ij}=e^{i\hat n_{\text{L}}\hat Q_i} e^{i\hat n_{\text{L}}\hat Q_j} e^{-i\hat n_{ \text{L}}\hat Q_i} e^{-i\hat n_{\text{L}}\hat Q_j}= e^{-iC_{ij}\hat n_{\text{L}}^2},
\end{equation}
which means, the mechanical commutator can be fully encoded into a nonlinear Kerr-like optical phase. Consequently, the output optical mode after optomechanical interaction is 
\begin{equation}
\hat{\rho}_{\text{tot,out}} = (U_{ij} \vert \alpha \rangle \langle \alpha \vert U_{ij}^\dagger)
	\otimes \hat{\rho}_{\text{M}}.
\end{equation}
After the optomechanical interaction the output optical beam is given by
\begin{equation}
\hat a_{\text{L,out}}=U_{ij}^\dagger \hat a_{\text{L}}U_{ij} = \hat a_{\text{L}} e^{-iC_{ij}(2\hat{n}_{\text{L}}-1)}.
\end{equation}
If we consider that the input beam is a coherent state 
\begin{equation}
\vert \alpha\rangle =e^{-\vert \alpha\vert^2/2} \sum_{n=0}^{\infty}
\frac{\alpha^n}{\sqrt{n!}} \vert n \rangle,\;\alpha\in \mathbb{C},
\end{equation}
then the expectation value is given by
\begin{equation}\label{aLoutexpect}
\langle \hat a_{\text{L,out}} \rangle = \alpha\mathcal{A}_{ij}e^{-i\Phi_{ij}},
\end{equation}
where
\begin{eqnarray}\label{AijPhiij}
\mathcal{A}_{ij} &=& \exp\left[n_{\text{L}}(\cos2C_{ij}-1)\right], 
\nonumber \\
\Phi_{ij} &=& C_{ij} + n_{\text{L}}\sin2C_{ij}.
\end{eqnarray}
 For a calibrated mean photon number, the optical phase determines the projected commutator $C_{ij}$ within an appropriately selected local branch. However, each interaction loop provides only one projection of the underlying commutation matrix. Complete reconstruction therefore requires multiple independently calibrated phase-space interaction directions. 
 \subsection{Optical readout from Stokes-like measurements}
 To reconstruct the optical amplitude and phase associated with each projection, we employ Stokes-like measurements \cite{stokes1,stokes2,stokes3,stokes4}.
For Stokes-like measurement we let $\hat{a}_{\text{L,out}}$ to interact with the phase-shifted reference beam $\hat{a}_{\text{r}}e^{i\phi}$, which is passed through a $50-50$ beam-splitter. After interaction, the resultant modes are
\begin{equation}
	\hat{a}_{\pm} = \frac{1}{\sqrt{2}}(\hat{a}_{\text{L,out}} \pm \hat{a}_{\text{r}}e^{i\phi}).
\end{equation}
Corresponding number operators are $\hat{n}_{\pm}= \hat{a}_{\pm}^\dagger \hat{a}_{\pm}$. The photon-number difference is
\begin{equation}\label{Sphi}
	\hat{S}(\phi) = \hat{n}_{+} - \hat{n}_{-} = \hat{a}_{\text{L,out}}^\dagger  \hat{a}_{\text{r}}e^{i\phi} + \hat{a}_{\text{r}}^\dagger \hat{a}_{\text{L,out}}  e^{-i\phi}.
\end{equation}
The measured photocurrents $I_{\pm}(\phi)$ are proportional to the expectation values of $\hat{n}_{\pm}$, respectively.
We prepare the reference beam as coherent state $\vert \beta\rangle_{\text{r}}$ with coherent amplitude $\beta$, and the input coherent amplitude is $\alpha$. Without loss of generality, we choose the optical phase convention such that $\alpha>0,\beta>0$, with their relative phase incorporated into the controllable phase $\phi$.  Using ~\eqref{aLoutexpect}, from ~\eqref{Sphi}, we can write the expectation value of the first-order Stokes measurenet as
\begin{equation}
\langle \hat{S}(\phi)\rangle = 2\alpha\beta\mathcal{A}_{ij} \cos(\phi+\Phi_{ij}).
\end{equation} 
 With two set of measurements with reference phase-shift angle $\phi=0,\pi/2$, we can write
 \begin{eqnarray}\label{S0Spi2}
 \langle\hat{S}(0)\rangle &=& 2\alpha\beta\mathcal{A}_{ij}\cos\Phi_{ij},\\
 \langle\hat{S}(\pi/2)\rangle &=& -2\alpha\beta\mathcal{A}_{ij}\sin\Phi_{ij}.
 \end{eqnarray}
Accoringly, both the amplitude $\mathcal{A}_{ij}$ and nonlinear phase $\Phi_{ij}$ can completely be expressed in terms of experimentally accesible Stokes-parameters as follows.
\begin{eqnarray}
\mathcal A_{ij} &=& \frac{\sqrt{\langle\hat{S}(0)\rangle^2 + \langle\hat{S}(\pi/2)\rangle^2}}{2\vert \alpha\beta\vert},\\
\Phi_{ij} &=& \operatorname{atan2}\left(-\langle\hat{S}(\pi/2)\rangle,
\langle\hat{S}(0)\rangle\right)\pmod{2\pi},
\end{eqnarray}
where $\operatorname{atan2}$ denotes the quadrant-sensitive inverse tangent. After experimental determination, we can use ~\eqref{AijPhiij}, and obtain following simultaneous equations for the commutator $C_{ij}$.
\begin{equation}\label{Cijsimul1}
\ln\mathcal{A}_{ij}=n_{\mathrm{L}}(\cos 2C_{ij}-1),\;
\Phi_{ij}=C_{ij}+n_{\mathrm{L}}\sin 2C_{ij}.
\end{equation}
 For an independently calibrated mean interacting photon number, ~\eqref{Cijsimul1} enable the determination of the projected commutator within an appropriately selected phase branch. In principle, simultaneous estimation of the interaction strength and mean photon number may also be investigated, subject to additional calibration and identifiability conditions. In the present work, we assume that the mean interacting photon number is independently known.\\
Now suppose that the projected commutator is sufficiently small  ($ (1+2n_{\text{L}})\vert C_{ij}\vert\ll 1 $),  such that we can neglect the higher order terms, and simplify ~\eqref{AijPhiij} as
\begin{eqnarray}
\mathcal{A}_{ij} &=& e^{-2n_{\mathrm{L}}C_{ij}^2 +\mathcal{O}(n_{\mathrm{L}}C_{ij}^4)},
 \\ 
\Phi_{ij} &=& (1+2n_{\mathrm{L}})C_{ij}-\frac{4}{3}n_{\mathrm{L}}C_{ij}^3 +\mathcal{O}(n_{\mathrm{L}}C_{ij}^5). \label{phijapprox}
\end{eqnarray}
From Eq.~\eqref{phijapprox}, considering upto leading order we get
\begin{equation}
C_{ij}\simeq \frac{\Phi_{ij}}{1+2n_{\mathrm{L}}}= \frac{\operatorname{atan2}(-\langle\hat{S}(\pi/2)\rangle,
	\langle\hat{S}(0)\rangle)}{1+2n_{\text{L}}}.
\end{equation}
If the phase $\Phi_{ij}$ is also small, one can express $C_{ij}$ in terms terms of Stokes-parameters from ~\eqref{S0Spi2} as
\begin{equation}\label{CijsmallPhi}
C_{ij}= h_i^T \Omega h_j \simeq - \frac{\langle\hat{S}(\pi/2)\rangle}{(1+2n_{\text{L}})\langle\hat{S}(0)\rangle}.
\end{equation}
For an identical photodetectors with efficiency $\epsilon_d$ and detection interval $T_d$, the ideal ensemble-averaged difference current is
\begin{equation}
J(\phi) =\langle I_{+}(\phi)-I_{-}(\phi)\rangle = \frac{e\epsilon_d}{T_d} \langle\hat{S}(\phi)\rangle,
\end{equation}
where $e$ is the unit charge (charge of an electron). Common multiplicative detector-response factors cancel from the ratio of the ensemble-averaged difference currents in ~\eqref{CijsmallPhi}, provided that the detectors are balanced and their responses are independent of the reference phase. Thus for small commutator limit and small Kerr-phase limit, the result is detector independent. In particular,
\begin{equation}\label{Cijratiostokes} 
C_{ij}=	h_i^T\Omega h_j\simeq -\frac{\langle I_+(\pi/2)-I_-(\pi/2)\rangle}{(1+2\vert\alpha\vert^2)\langle I_+(0)-I_-(0)\rangle}.
\end{equation}
It is worth noting that ~\eqref{Cijratiostokes} is independent to the amplitude of reference beam. Now ~\eqref{Cijratiostokes}  provides a projection of commutator matrix $\Omega$ onto two measurement settings $h_1$ and $h_2$. We wish full (or at least identify maximal possibility) tomography of $\Omega$. For this purpose, suppose we prepare four independently calibrated phase-space directions $h_1,h_2,h_3,h_4$ and construct the $4\times 4$ matrix $\Pi_{h}$  for all possible  independent calibration as 
\begin{equation}\label{Pih}
\Pi_{h}= (h_1^T, h_2^T,h_3^T,h_4^T)^T.
\end{equation} 
Thus, we can write the experimentally achievable phase-matrix $C$ with the commutator matrix $\Omega$ as
\begin{equation}\label{COmegaconnection}
	C=\Pi_h\Omega \Pi_h^T.
\end{equation}
The necessary and sufficient condition to obtain $\Omega$ uniquely is that the projection matrix of measurement settings $\Pi_h$ is invertible, i.e., $\text{rank}(\Pi_h)=4$. However, from the interaction coupling ~\eqref{coupling}, we see that $\text{rank}(\Pi)_h\le 2$. Since for any rank $r$ operator $\Pi_h$,  the antisymmetric bilinear form $\Pi_h \Omega \Pi_h^T$,
restricted to an $r$-dimensional subspace has $\frac{r(r-1)}{2}$
independent components,  we can actually uniquely determine one independent parameter of $\Omega$ for our present case $r=2$, whatever repeated measurement we perform in this measurement settings. Now we wish to investigate whether delayed measurement do better.
\section{Identifiability under delayed optomechanical measurements}
Let us consider two position-dependent mechanical observables interacting with the optical field at different instants of time,
\begin{equation}
\hat{Q}_i(t_1)=h_i^T\hat{R}(t_1),\;
\hat{Q}_j(t_2)=h_j^T\hat{R}(t_2),
\end{equation}
where
\begin{equation}
h_i=T_{\text{int}}(g_{i1}, g_{i2}, 0, 0)^T.
\end{equation}
With the help of~\eqref{delayedcommut}, the corresponding unequal-time commutator can be expressed as
\begin{eqnarray}\label{uneqt}
[\hat{Q}_i(t_1),\hat{Q}_j(t_2)] = iC_{ij}(\tau)\mathbb{I},\nonumber \\
\mbox{with}\; C_{ij}(\tau) = h_i^Te^{\tau\Omega G/\hbar}\Omega h_j.
\end{eqnarray}
Although the unequal-time commutators contain information about the momentum sector through the mechanical propagator, we shall demonstrate that the complete set of delayed position-dependent commutators is insufficient to uniquely reconstruct an unrestricted commutation matrix.
The two-dimensional anisotropic oscillator characterized by ~\eqref{Gosc}.
Let us consider an alternative commutation matrix
\begin{eqnarray}\label{TL}
	\tilde{\Omega} &=& T\Omega T^T,\; \text{with}\; T=\left(\begin{array}{cc}
		\mathbb{I}_2&0\\
		0&L 
		\end{array}\right),\nonumber \\
	&& L^TM^{-1}L = M^{-1},
\end{eqnarray}
which preserves the quadratic Hamiltonian matrix as
\begin{equation}
T^TGT=G.
\end{equation}
Consequently, the dynamical matrix corresponding to the transformed commutation algebra is
\begin{equation}
\tilde{A} =\hbar^{-1}\tilde{\Omega} G=TAT^{-1},
\end{equation}
whence the corresponding mechanical propagators satisfy
\begin{equation}
\tilde{S}(\tau) =e^{\tau \tilde{A}}=TS(\tau)T^{-1}.
\end{equation}
On the other hand, since the optomechanically accessible interaction directions are restricted to the position sector, the unequal-time commutators associated with the transformed commutation matrix satisfy
\begin{equation}
\tilde{C}_{ij}(\tau) =h_i^T\tilde{S}(\tau)\tilde{\Omega} h_j=C_{ij}(\tau).
\end{equation}
The nontrivial transformations satisfying ~\eqref{TL} can be parametrized as
\begin{equation}
L=M^{1/2}\mathcal{O}M^{-1/2},\; \text{with}\; \mathcal{O}^T\mathcal{O}=\mathbb{I}_2.
\end{equation}
In particular, for a continuous family of rotations one can use the parametrization
\begin{equation}
\mathcal{O}(\gamma)=\left(\begin{array}{cc}
\cos\gamma & -\sin\gamma \\
\sin\gamma & \cos\gamma
\end{array}\right),
\end{equation}
and obtain
\begin{equation}
L= \left(\begin{array}{cc}
	\cos\gamma & -\sqrt{\frac{m_1}{m_2}}\sin\gamma\\
	\sqrt{\frac{m_2}{m_1}}\sin\gamma & \cos\gamma
\end{array}\right).
\end{equation}
Therefore, generically, infinitely many distinct commutation matrices related yield identical unequal-time position-dependent commutators. Moreover, expanding the mechanical propagator appearing in ~\eqref{uneqt}, we obtain
\begin{equation}
C_{ij}(\tau)=h_i^T\Omega h_j +\frac{\tau}{\hbar} h_i^T\Omega G\Omega h_j + \cdots.
\end{equation}
For instance, if we consider $m_1=m_2=m$, and the commutation matrix $\Omega_{\text{can}}$ ($d=2$ in ~\eqref{Omegacan}), then the transformed matrix reads
\begin{equation}
	\tilde{\Omega}= \hbar\left(\begin{array}{cc}
0 & L^T\\
-L & 0
	\end{array}\right).
\end{equation}  
For every $\gamma$, both $\Omega$ and $\tilde{\Omega}$ provide the commutation relations
\begin{equation}
	[\hat{x}_\alpha(\tau), \hat{x}_{\beta}(0)] = - \frac{i\hbar}{m\omega_{\alpha}} \sin(\omega_{\alpha}\tau) \delta_{\alpha\beta} \mathbb{I}; \; \alpha,\beta=1,2.
\end{equation}
Here $\delta_{ab}$ is the Kronecker-delta.
Thus, neither increasing the number of delayed measurements nor accessing higher-order temporal derivatives of the projected commutators can remove the ambiguity.
This establishes that the mapping from the unknown commutation matrix to the complete set of unequal-time position-dependent commutators is not injective for a fixed quadratic Hamiltonian. The obstruction is therefore structural rather than a consequence of insufficient measurement precision. To overcome this restriction, additional independently calibrated phase-space interaction directions are required. In the following section, we investigate an engineered photon-number dependent momentum-shift interaction \cite{photondepend1,photondepend2,momentumshift} that enables direct access to the momentum sector and permits the construction of a nonsingular measurement-setting matrix. However, since the intrinsic assumption of the canonical commutation relations behind the derivation of the effective Hamiltonian with momentum shifted by radiation pressure, a direct adoption of the formalism  prescribed in \cite{photondepend1,photondepend2,momentumshift} needs to be revisited. The pioneering work of C. K. Law in \cite{radiationpressure} demonstrates the method of construction of  Hamiltonian formalism for an interaction between a moving mirror and radiation pressure. However, we have already seen that the single-mode approximation  is insufficient to demonstarte the probe of position momentum coupling. It requires multimode (at least two modes) radiation pressure. In the following section we derive our required Hamiltonian from first principle.
\section{Hamiltonian formulation for moving mirror and multimode radiation pressure  }
Let us  revisit the one-dimensional scenario, in which we consider a one-dimensional cavity with one fixed mirror at $x=0$ and another movable mirror of mass $m$ is at $x=q(t)$ under potential $V(q)$ \cite{radiationpressure}. The wave equation for the electromagnetic (EM) field satisfied by the vector potential  $A$ in the region $0\le x\le q(t)$ is given by
\begin{equation}\label{maxwell1}
\Box^2 A=0,\; \Box^2=\nabla^2-(1/c^2)\partial_{tt},
\end{equation}
whereas the nonrelativistic ($\vert\dot{q}\vert\ll c$) equation of motion of the mirror is given by
\begin{equation}\label{mirroneq}
	m\ddot{q}=-\partial_{q}V+  (c^2/2)(\partial_{x}A)^2 \vert_{x=q(t)}.
\end{equation}
We impose the moving boundary conditions (b.c)
\begin{equation}\label{bc1}
	A(0,t)= A(q(t),t)=0.
\end{equation}
Here $c$ is the speed of light in vacuum, in one-dimension case $\nabla^2=\partial_{xx}$.  The solution of ~\eqref{maxwell1} under the b.c ~\eqref{bc1} can be written in terms of cavity-mode basis (Fourier-basis) as
\begin{eqnarray}\label{Amode}
	A(x,t) &=& \sum_{k=1}^{\infty} Q_k(t) \varphi_k(x,q), \nonumber \\
	\mbox{with} \; \varphi_k(x,q) &=& \sqrt{2/q} \sin (k\pi x/q).
\end{eqnarray}
  Using ~\eqref{Amode} in ~\eqref{maxwell1} and ~\eqref{mirroneq}, we write
\begin{eqnarray}
	\ddot{Q}_k = -\omega_k^2Q_k + 2(\dot{q}/q) \sum_{j}g_{kj} \dot{Q}_j  \nonumber \\
	 + ((q\ddot{q} - \dot{q}^2 )/q^2) \sum_{j} g_{kj}Q_j + (\dot{q}^2/q^2) \sum_{jl} g_{jk} g_{jl} Q_l, \label{Qkdot} \\
	 	m\ddot{q}= -\partial_{q}V + (1/q) \sum_{k,j} (-1)^{k+j} \omega_k\omega_j Q_k Q_j, \label{mddot}
\end{eqnarray}
respectively, where the instantaneous mode frequencies are $\omega_k(q)=k\pi c/q$, and
\begin{equation}
	g_{kj}=q\int_{0}^{q} \varphi_{j} \partial_{q} \varphi_{k}dx = \left\{ \begin{array}{cc}
		 \frac{(-1)^{k+j}2kj}{(j^2-k^2)}, & k\neq j\\
		0, & k=j.
	\end{array}\right.
\end{equation}
One of the choice of the Lagrangians for equation of motions ~\eqref{mddot} and ~\eqref{Qkdot} can be written as
\begin{eqnarray}
	\mathcal{L}= \frac{1}{2}m\dot{q}^2 - V(q) + \frac{1}{2} \sum_{k} (\dot{Q}_k -\frac{\dot{q}}{q}\sum_{j} g_{kj}Q_j)^2 \nonumber \\
	 -\frac{1}{2} \sum_{k} \omega_k^2(q) Q_k^2.
\end{eqnarray}
The canonical momentum $P_k=\partial_{\dot{Q}_k}\mathcal{L}$ and  $p=\partial_{\dot{q}}\mathcal{L}$, conjugate to $Q_k$ and $q$, respectively are 
\begin{equation}
	p=m\dot{q}-\frac{1}{q} \sum_{k,j} g_{kj} P_k Q_j,\; P_k= \dot{Q}_k -\frac{\dot{q}}{q} \sum_j g_{kj} Q_j.
\end{equation}
Using the Legendre transformation
\begin{equation}
	H=p\dot{q}+\sum_{k} P_k\dot{Q}_k -\mathcal{L},
\end{equation}
we obtain the Hamiltonian of the optomechanical setting as
\begin{eqnarray}\label{classh}
	H=\frac{(p+\Gamma)^2}{2m} + V(q) + \frac{1}{2} \sum_{k}(P_k^2 +\omega_k^2 Q_k^2),\\ \text{with}\;
	\Gamma(q)= \frac{1}{q} \sum_{k,j} g_{kj} P_kQ_j.\nonumber
\end{eqnarray}
For a mechanically two-dimensional oscillator coupled to a one-dimensional optical cavity of equilibrium length $l_0$, we assume that the instantaneous cavity length depends linearly on the mechanical displacement
\begin{equation}
	q = l_0 + d_1 x_1 + d_2 x_2 \implies \dot{q} = d_1 \dot{x}_1 + d_2 \dot{x}_2,
\end{equation} 
the canonical mechanical momenta  for the corresponding classical Lagrangian are
\begin{equation}
p_\mu=m_\mu\dot{x}_\mu - d_\mu \Gamma;\; \mu=1,2.
\end{equation}
Accordingly, the two-dimensional Hamiltonian reads
\begin{equation}
H=\sum_{\mu=1}^2 \frac{(p_\mu+ d_\mu\Gamma)^2}{2m_\mu} + V + \frac{1}{2} \sum_k (P_k^2+\omega_k^2Q_k^2).
\end{equation}
Note that if we consider only single mode then since $g_{11}=0$, we have $\Gamma=0$. So, if we wish to have coordinate momentum coupling through nonzero $\Gamma$ we need at least two modes. Motivated by the classical Hamiltonian ~\eqref{classh}, we adopt its symmetrically ordered quantum counterpart as the effective Hamiltonian of the optomechanical systems as
\begin{eqnarray}\label{quanth}
\hat{H}=\sum_{\mu=1}^2 \frac{(\hat{p}_\mu+ d_\mu\hat{\Gamma})^2}{2m_\mu} + \frac{1}{2} \sum_k (\hat{P}_k^2+\omega_k^2\hat{Q}_k^2) \nonumber\\ 
+ V(\hat{x}_1,\hat{x}_2)  \;\text{with}\; \hat{\Gamma}(\hat{q})= \frac{1}{\hat{q}} \sum_{k,j} g_{kj} \hat{P}_k\hat{Q}_j.
\end{eqnarray}
Note that, we do not assume the canonical commutation relations.  The optical field operators are assumed to satisfy the independently characterized bosonic commutation relations
\begin{equation}
	[\hat{a}_k,\hat{a}_j^\dagger]= \delta_{kj},
\end{equation}
where we define the optical-modes at equilibrium as
\begin{eqnarray}
	\hat{Q}_k=\sqrt{ \frac{\hbar}{2\omega_{k0}}}(\hat{a}_k+\hat{a}_k^\dagger),\;
	\hat{P}_k= i\sqrt{\frac{\hbar\omega_{k0}}{2}}(\hat{a}_k^\dagger-\hat{a}_k);\\ \omega_{k0}=k\pi c/l_0.
\end{eqnarray}
Consequently, we obtain 
\begin{equation}
	\hat{\Gamma}_0= \frac{i\hbar}{2l_0} \sum_{k,j}  \sqrt{k/j} g_{kj} ( \hat{a}_k^\dagger \hat{a}_j^\dagger - \hat{a}_k\hat{a}_j + \hat{a}_k^\dagger \hat{a}_j - \hat{a}_j^\dagger \hat{a}_k),
\end{equation}
which redunes for two modes $k$ and $j$ with $k\neq j$ as
\begin{equation}
	\hat{\Gamma}_0^{(2)}= i\kappa_{kj}(\hat{a}_k^\dagger \hat{a}_j - \hat{a}_j^\dagger \hat{a}_k) + i\zeta_{kj} (\hat{a}_k^\dagger \hat{a}_j^\dagger - \hat{a}_k\hat{a}_j),
\end{equation}
where the photon-exchange parameter $\kappa_{kj}$ and two-photon creation-annihilation coefficient $\zeta_{kj}$ are given by 
\begin{equation}
	\kappa_{kj} =  \frac{(-1)^{k+j}\hbar \sqrt{jk}}{l_0(j-k)},\;
	\zeta_{kj} = \frac{(-1)^{k+j+1} \hbar \sqrt{jk}}{l_0(j+k)}.
\end{equation}
Relative strength of two-photon contribution is thus
\begin{equation}
\nu_{k,j}=	\vert \zeta_{kj}/\kappa_{kj}\vert =\vert j-k\vert/(j+k),
\end{equation}
tends to $\nu_{k,{k+1}}\to 1/(2k+1) \to 0$ for two neighboring high-frequency modes $j=k+1$, $k\gg 1$. In other words, at high frequency limit if we consider two neighboring modes, the photon-exchange contribution dominates the pair-creation contributions. In particular,
\begin{equation}
	\hat{\Gamma}_0^{(2)} \simeq i\kappa_{kj} (\hat{a}_k^\dagger \hat{a}_j - \hat{a}_j^\dagger \hat{a}_k) =-\kappa_{kj} (\hat{n}_{+}-\hat{n}_{-}),
\end{equation} 
where $\hat{n}_{\pm}=\hat{b}_{\pm}^{\dagger}\hat{b}_{\pm}$ stand for the number operators corresponding to the optical supermodes in diagonal representation given by
\begin{equation}
	\hat{b}_{\pm}= \frac{1}{\sqrt{2}}(\hat{a}_{k}\mp i \hat{a}_j),\; \text{with}\; [\hat{b}_{i},\hat{b}_j^\dagger]= \delta_{ij};\; i,j=\pm.
\end{equation}
Suppose we  prepared the optical state $\vert \psi_{\text{L}}\rangle = \vert \alpha_{+}\rangle_{+} \otimes \vert \alpha_{-}\rangle_{-}$, where $\vert \alpha_{\pm}\rangle_{\pm}$ are eigenstates of $\hat{b}_{\pm}$, respectively. The total photon-number operator  and photon-number difference operator $\hat{N}_{\pm}=\hat{n}_{+}\pm \hat{n}_{-}$, respectively, commutes to each other. Within the mode-stabilized, number-conserving approximation, the position-dependent interaction couples to $\hat{N}_{+}$, whereas the momentum-dependent interaction couples to $\hat{N}_{-}$. 
In particular, we assume an effectively stabilized two-supermode regime in which optical supermode mixing, residual pair processes, and interactions with other cavity modes are negligible over the complete interaction sequence. Moreover,  we  neglect the variation of the momentum-shift coefficient over the relevant mechanical displacement range. Accordingly, we adopt the following independently calibratable, photon-number conserving effective Hamiltonian.
\begin{eqnarray}
&&\hat{H}_{\mathrm{tot}} =\hat{H}_{\mathrm{M}} -\hbar\hat{N}_{+}(g_1\hat{x}_1+g_2\hat{x}_2) +\hbar\Lambda\hat{N}_{-}^2 \nonumber \\
&&- \hat{N}_{-}\left(\frac{\kappa_1}{m_1}\hat{p}_1+\frac{\kappa_2}{m_2}\hat{p}_2\right)
;\Lambda=\frac{1}{2\hbar} (\frac{\kappa_1^2}{m_1}+\frac{\kappa_2^2}{m_2}).
\end{eqnarray}
Note that the nominal coupling coefficient $\kappa_{kj}$ is determined by the cavity geometry and optical-mode indices, independent to the mechanical commutator. In particular, the coupling constants for two modes $j$ and $k$ reads
\begin{eqnarray}
	g_\mu= \frac{\pi c (k+j)}{2l_0^2}d_\mu,
	\kappa_\mu= \frac{(-1)^{j+k} \hbar \sqrt{jk}}{l_0(j-k)}d_\mu; \mu=1,2.
\end{eqnarray}
The coupling constants satisfy the constraint $\kappa_1/g_1=\kappa_2/g_2$. For cavity-interaction orientation at angles $\pm \pi/4$,  we have
$d^{(\pm)}=(d_1,d_2)^T=\frac{1}{\sqrt{2}}(1,\pm 1)^T$, which we shall use from now on.
\section{Construction of full commutation matrix from two optical modes}
For the $i$-th interaction setting, define
\begin{eqnarray}
\hat{Q}_i^{(x)}=T_{\mathrm{int}}(g_{i1}\hat{x}_1+g_{i2}\hat{x}_2),\\
\hat{Q}_i^{(p)}=\frac{T_{\mathrm{int}}}{\hbar}\left(\frac{\kappa_{i1}}{m_1}\hat{p}_1 + \frac{\kappa_{i2}}{m_2}\hat{p}_2\right).
\end{eqnarray}
Then the impulsive evolution operator becomes
\begin{equation}\label{Uipm}
U_i^{(\pm)} = e^{-i\Lambda_i T_{\mathrm{int}}\hat{N}_{-}^2} e^{\pm i[\hat{N}_{+}\hat{Q}_i^{(x)} +s_i \hat{N}_{-}\hat{Q}_i^{(p)}]},
\end{equation}
The sign $s_i=\pm 1$ controls the momentum contribution, whereas the superscript $(\pm)$ controls the sign of the complete mechanical interaction. If we define
\begin{equation}
F_i=\hat{n}_{+}\hat{Q}_i + \hat{n}_{-}\hat{Q}_{\bar{i}},
\end{equation}
where the index $\bar{i}$ stands for $\{\bar{1}=3, \bar{2}=4,\bar{3}=1,\bar{4}=2\}$, and
\begin{equation}
	\hat{Q}_i= \hat{Q}_i^{(x)}+s_i \hat{Q}_i^{(p)},\;
	\hat{Q}_{\bar{i}}= \hat{Q}_i^{(x)}-s_i \hat{Q}_i^{(p)},
\end{equation}
then ~\eqref{Uipm} can be written in a convenient form 
\begin{equation}
	U_i^{(\pm)}  = e^{-i\Lambda_i T_{\mathrm{int}}\hat{N}_{-}^2} e^{\pm i \hat{F}_i}.
\end{equation}
The commutators    
\begin{equation}
	[\hat{F}_i,\hat{F}_j] = i [C_{ij}\hat{n}_{+}^2 + C_{\bar{i}\bar{j}} \hat{n}_{-}^2 + (C_{i\bar{j}}+C_{\bar{i}j})\hat{n}_{+}\hat{n}_{-}],
\end{equation}
depend only on optical modes, hence commutes with each interaction genarators. Hence,
\begin{equation}
	e^{i\hat{F}_i} e^{i\hat{F}_j} e^{-i\hat{F}_i}e^{-i\hat{F}_j}= e^{-[\hat{F}_i,\hat{F}_j]}.
\end{equation}
In other words, the  optomechanical unitary evolution factorizes as
\begin{equation}
\hat{U}_{\mathrm{tot},ij}^{(\pm)} =U_{ij}^{(\pm)}\otimes I_{\mathrm{M}}.
\end{equation}
Hence, for an initially uncorrelated optomechanical state, the final state in the ideal impulsive regime is given by
\begin{equation}
\hat{\rho}_{\mathrm{tot,out}}^{(\pm)} =\hat{\rho}_{\mathrm{L,out}}^{(\pm)} \otimes \hat{\rho}_{\mathrm{M}},
\end{equation}
where
\begin{equation}
\hat{\rho}_{\mathrm{L,out}}^{(\pm)}= U_{ij}^{(\pm)}\hat{\rho}_{\mathrm{L,in}} (U_{ij}^{(\pm)})^\dagger.
\end{equation}
In the two-mode Fock basis,
\begin{equation}
U_{ij}^{(\pm)}\vert n,m\rangle =e^{-i f_{ij}^{(\pm)}(n,m)}\vert n,m\rangle,
\end{equation}
where
\begin{equation}
f_{ij}^{(\pm)}(n,m) =K_{ij,++}^{(\pm)}n^2+ K_{ij,--}^{(\pm)}m^2+ 2K_{ij,+-}^{(\pm)}nm.
\end{equation}
Therefore,
\begin{eqnarray}
\rho_{\mathrm{out}}^{(\pm)}(n,m;n',m')=\rho_{\mathrm{in}}(n,m;n',m')\nonumber \\ e^{-i[f_{ij}^{(\pm)}(n,m)-f_{ij}^{(\pm)}(n',m')]}.
\end{eqnarray}
Hence, the output modes
\begin{equation}
\hat{b}_{\pm,\mathrm{out}}^{(\sigma)} = \hat{b}_{\pm} e^{-i[K_{ij,\pm\pm}^{(\sigma)}(2\hat{n}_{\pm} -I) + 2K_{ij,+-}^{(\sigma)}\hat{n}_{\mp}]}.
\end{equation}
Here we use index $\sigma=\pm1 $ for the loop-orientation and $\mu=\pm$ for the supermode $\hat{b}_{\pm}$. If we prepare initial states at coherent state $\vert\psi_{\mathrm{L}}\rangle
=\vert\alpha_+\rangle_+\otimes\vert\alpha_-\rangle_-$, then the expectation values are given by 
\begin{equation}
\langle\hat{b}_{\mu,\mathrm{out}}^{(\sigma)}\rangle = \alpha_\mu A_{ij,\mu}^{(\sigma)}
e^{-i\Phi_{ij,\mu}^{(\sigma)}},
\end{equation}
where the amplitudes and nonlinear phase reads
\begin{eqnarray}
 \ln  A_{ij,\mu}^{(\sigma)}=\bar{n}_\mu(\cos 2K_{ij,\mu\mu}^{(\sigma)}-1) \nonumber \\ +\bar{n}_{-\mu} (\cos 2K_{ij,+-}^{(\sigma)}-1),\\
\Phi_{ij,\mu}^{(\sigma)}= K_{ij,\mu\mu}^{(\sigma)}+\bar{n}_\mu\sin 2K_{ij,\mu\mu}^{(\sigma)} \nonumber \\ 
+ \bar{n}_{-\mu}\sin 2K_{ij,+-}^{(\sigma)};\; \bar{n}_\pm=\vert \alpha_\pm\vert^2.
\end{eqnarray}
If both supermodes be populated with equal, independently calibrated mean photon numbers,
$\bar{n}_+=\bar{n}_-=\bar{n}>0$, and we perform the experiment for two different optical populations,
\begin{equation}
	\bar{n}_+^{(r)}=\bar{n}_-^{(r)} =\bar{n}^{(r)},\; r=1,2,
\end{equation}
then we can write the commutation matrix elements in terms of measured phase as follows.
\begin{eqnarray}\label{Cijmeasured}
C_{ij}=\frac{1}{2(\bar{n}^{(2)}-\bar{n}^{(1)})} \{\bar{n}^{(2)}[\Phi_{ij,+}^{(+)}\bar{n}^{(1)}
-\Phi_{ij,+}^{(-)}\bar{n}^{(1)}] \nonumber\\
 - \bar{n}^{(1)}[\Phi_{ij,+}^{(+)}\bar{n}^{(2)}-\Phi_{ij,+}^{(-)}\bar{n}^{(2)}]\}.
\end{eqnarray}
Similarly, $C_{\bar{i}\bar{j}}$ is obtained by replacing the supermode index $(+)$ with $(-)$. Thus the pair of measurements $(i,j)$ we can construct full commutation matrix as shown in Table-~\ref{tab:table1}. 
\begin{table}[htbp]
	\centering
	\caption{Projected commutators from four distinct pairs}
	\label{tab:table1}
	\begin{tabular}{l c r}
		\toprule
		pair $(i,j)$ & Information from $\hat{b}_{+}$ & Information from $\hat{b}_{-}$\\
		\hline
	$(1,2)$	& $C_{12}$ &	$C_{34}$\\
	 $(1,4)$	& $C_{14}$ &	$-C_{23}$\\
	 $(1,3)$	& $C_{13}$ &	$-C_{13}$\\
	 $(2,4)$	& $C_{24}$ &	$-C_{24}$\\
		\hline
	\end{tabular}
\end{table} 
Thus, four distinct pairs, each studied with the two loop orientations and two calibrated optical populations, suffice to construct $\Omega$ provided $\Pi_{h}$ is nonsingular.
Similar to ~\eqref{Pih},we set the measurement settings
\begin{equation}
	\Pi_h=(h_1^T,h_2^T,h_3^T,h_4^T)^T,
\end{equation} 
with
\begin{eqnarray}
	h_1=T_{\text{int}}\left(\begin{array}{c}
		g_1 \\
		g_2\\
		\frac{\kappa_1}{\hbar m_1}\\
		\frac{\kappa_2}{\hbar m_2}
	\end{array}\right),\;
	h_2=T_{\text{int}}\left(\begin{array}{c}
		g_1 \\
		-g_2\\
		\frac{\kappa_1}{\hbar m_1}\\
		-\frac{\kappa_2}{\hbar m_2}
	\end{array}\right),\\
	h_3=T_{\text{int}}\left(\begin{array}{c}
		g_1 \\
		g_2\\
		-\frac{\kappa_1}{\hbar m_1}\\
		-\frac{\kappa_2}{\hbar m_2}
	\end{array}\right),\;
	h_4=T_{\text{int}}\left(\begin{array}{c}
		g_1 \\
		-g_2\\
		-\frac{\kappa_1}{\hbar m_1}\\
		\frac{\kappa_2}{\hbar m_2}
	\end{array}\right).
\end{eqnarray}
Now, our $\Pi_h$ has $\text{rank}(\Pi_h)=4$, and  invertible, since for $d_j^2=1/2$, we get
\begin{equation}
	\text{det}(\Pi_h)= \frac{\pi^2 c^2 kj(k+j)^2 T_{\text{int}}^4}{m_1m_2 l_0^6(j-k)^2} >0.
\end{equation}
What follows is that we can now uniquely express the entire commutator matrix in terms of measurable and controllable parameters as
\begin{equation}
	\Omega= \Pi_h^{-1} C (\Pi_h^{-1})^T.
\end{equation}
Explicitly written
\begin{eqnarray}
	\Omega_{12} = -\frac{1}{8T_{\mathrm{int}}^2g_1g_2}(C_{12}+C_{14}-C_{23}+C_{34}), \label{eq1} \\ 
	\Omega_{13} = -\frac{\hbar m_1}{8T_{\mathrm{int}}^2g_1\kappa_1}(C_{13}+C_{14}+C_{23}+C_{24}), \label{eq2}\\
	\Omega_{14} = -\frac{\hbar m_2}{8T_{\mathrm{int}}^2g_1\kappa_2}(C_{12}+C_{13}-C_{24}-C_{34}), \label{eq3}\\
	\Omega_{23} = \frac{\hbar m_1}{8T_{\mathrm{int}}^2g_2\kappa_1}(C_{12}-C_{13}+C_{24}-C_{34}), \label{eq4}\\
	\Omega_{24} = -\frac{\hbar m_2}{8T_{\mathrm{int}}^2 g_2 \kappa_2}(C_{13} - C_{14} - C_{23} + C_{24}), \label{eq5}\\
	\Omega_{34} = -\frac{\hbar^2m_1 m_2}{8T_{\mathrm{int}}^2 \kappa_1 \kappa_2}(C_{12} - C_{14} + C_{23} + C_{34}). \label{eq6}
\end{eqnarray}
For consistency check, if we consider that, for canonical commutator limit only the commutators $[\hat{x}_1,\hat{p}_1]=[\hat{x}_2,\hat{p}_2]$ are nonzero, then we can correctly recover
\begin{equation}
	\Omega_{13}=\Omega_{24}=\hbar,
\end{equation}
while all other $\Omega_{ij}$ vanish. 
A statistically significant departure of the reconstructed commutation matrix from its canonical form would reveal a departure from the canonical algebra of the independently specified and calibrated phase-space observables. Such a departure may originate from effective interactions, noncanonical observable definitions or modifications of the underlying quantum algebra. Distinguishing these possibilities requires additional physical information and careful characterization of systematic uncertainties. We adopt the Stokes-like measurement protocol for actual readout of amplitudes and Kerr-phase from photocurrents measurements through Stokes-parameters.
\subsection{Experimental realization through Stokes-like measurements}
The preceding reconstruction is independent of the particular optical readout mechanism. As one experimentally accessible realization, we consider mode-resolved Stokes-like measurements of the two outgoing optical supermodes. Each optical supermode is combined with its corresponding coherent reference field $\hat{r}_\mu$, which is phase-shifter with angle $\phi$. After mixing of output optical modes with reference mode, the balanced beam splitter outputs are
\begin{equation}
\hat{c}_{\mu,\pm}^{(\sigma)} = \frac{\hat{b}_{\mu,\mathrm{out}}^{(\sigma)}\pm \hat{r}_\mu e^{i\phi}}{\sqrt2}.
\end{equation}
Then for the setting $(ij)$, the Stokes operator is given by 
\begin{equation}\label{Sphi1}
\hat{S}_{ij,\mu}^{(\sigma)}(\phi)=\hat{b}_{\mu,\mathrm{out}}^{(\sigma)\dagger} \hat{r}_\mu e^{i\phi} +\hat{r}_\mu^\dagger \hat{b}_{\mu,\mathrm{out}}^{(\sigma)}e^{-i\phi}.
\end{equation}
For coherent input amplitudes $\alpha_\mu,\beta_\mu>0$, the expectation value reads
\begin{equation}
\langle\hat{S}_{ij,\mu}^{(\sigma)}(\phi)\rangle= 2\alpha_\mu\beta_\mu A_{ij,\mu}^{(\sigma)} \cos(\Phi_{ij,\mu}^{(\sigma)}+\phi).
\end{equation}
Now for two Stokes measurements at angles $\phi=0,\pi/2$, we can write 
\begin{equation}
A_{ij,\mu}^{(\sigma)} = \frac{\sqrt{\langle\hat{S}_{ij,\mu}^{(\sigma)}(0)\rangle^2 + \langle\hat{S}_{ij,\mu}^{(\sigma)}(\pi/2)\rangle^2}}{2\alpha_\mu\beta_\mu}.
\end{equation}
\begin{equation}
\Phi_{ij,\mu}^{(\sigma)} =\operatorname{atan2}(- \langle \hat{S}_{ij,\mu}^{(\sigma)}(\pi/2) \rangle,\langle\hat{S}_{ij,\mu}^{(\sigma)}(0)\rangle).
\end{equation}
For balanced photodetectors, define the average measured current difference as
\begin{equation}
J_{ij,\mu}^{(\sigma)}(\phi) = \langle I_{ij,\mu,1}^{(\sigma)}(\phi) - I_{ij, \mu,2}^{(\sigma)}(\phi) \rangle.
\end{equation}
Thus the nonlinear phase (encodes commuation relations) is given by the average measured photocurrents  as
\begin{equation}
\Phi_{ij,\mu}^{(\sigma)} = \operatorname{atan2}(-J_{ij,\mu}^{(\sigma)}(\pi/2), J_{ij,\mu}^{(\sigma)}(0)),
\end{equation}
which can be directly substituted in ~\eqref{Cijmeasured} and determine the commutation matrix elements subsequently.
 \section{Conclusions}
We have developed an ancilla-assisted optomechanical framework for reconstructing a general central commutation algebra of mechanical phase-space observables without imposing the canonical commutation relations apriori. By exploiting the group-commutator structure of controlled four-pulse interactions, we have demonstrated that projected mechanical commutators can be encoded into a nonlinear Kerr-like optical phase. In the ideal impulsive regime, the optical and mechanical degrees of freedom become disentangled at the completion of the interaction loop, rendering the reconstruction independent of the initial mechanical state. Interference of the outgoing optical field with a phase-shifted coherent reference field enables the reconstruction of the induced optical amplitude and phase through Stokes-like measurements.\\
We have shown that the conventional position-dependent optomechanical interaction through single-mode optical beam is insufficient for reconstructing an unrestricted phase-space commutation matrix. Furthermore, for a fixed quadratic mechanical Hamiltonian, we have demonstrated that all unequal-time position commutators remain invariant under a continuous family of transformations acting on the inaccessible momentum sector. This establishes a structural identifiability obstruction that persists irrespective of the number of delayed measurements or their precision.\\
We have shown that a momentum-sensitive optomechanical interaction with a multimode radiation field can overcome the difficulty in achieving all four measurement directions for a four dimensional phase-space. The nonsingularity of the resulting measurement-setting matrix ensures the unique reconstruction of the entire central commutation matrix within the effective model.  An exact reconstruction protocol has been developed by simultaneously populating two optical supermodes and comparing oppositely oriented interaction loops at two independently calibrated optical populations. This procedure separates the mechanical commutator-induced phases from the background optical Kerr-like contribution. The reconstruction is independent of the particular optical detection mechanism, and mode-resolved Stokes-like measurements have been presented as an experimentally accessible realization.\\
The present investigation thus establishes an operational connection between the algebraic structure of quantum phase-space observables and optical interferometric measurements. A controlled realization of the optical-supermode reduction, independent calibration of the momentum-sensitive interactions, and quantitative characterization of finite-duration effects, optical losses and statistical uncertainties remain important requirements for actual experimental implementation of our proposed scheme.
\section{Acknowledgement}
Soham Bose and Pinaki Patra are grateful to ANRF (erstwhile SERB) for financial support through project grant (File No: EEQ/2023/000784).
\section{Author Declarations}
The authors have no conflicts to disclose.
\section{Availability of data}
Data sharing is not applicable to this article as no new data were created or analyzed in this study.

\end{document}